\documentclass[conference]{IEEEtran}
\IEEEoverridecommandlockouts
\usepackage{tcolorbox}

\tcbuselibrary{breakable}
\tcbuselibrary{skins}
\usepackage{amsmath}
\usepackage{empheq}
\usepackage{algorithmic}
\usepackage{graphicx}
\usepackage{subcaption}
\usepackage{mathtools}
\usepackage{xcolor}
\usepackage{comment}
\usepackage{amssymb}
\usepackage{mathtools}
\usepackage{ragged2e}
\usepackage{cite}
\usepackage[justification=centering]{caption}
\def\BibTeX{{\rm B\kern-.05em{\sc i\kern-.025em b}\kern-.08em
    T\kern-.1667em\lower.7ex\hbox{E}\kern-.125emX}}
    
\usepackage[utf8]{inputenc}
\usepackage{hyphenat}
\usepackage{algorithm}
\usepackage{multirow}
\usepackage{multicol}

\usepackage{caption}
\usepackage{subcaption}
\usepackage{mwe}

\usepackage{tabularx,booktabs}
\usepackage{makecell}

\usepackage[a4paper,
        bindingoffset=0.24in,
        left=.6in,
        right=.6in,
        top=1.9cm,
        bottom=4.5cm,
        footskip=.25in]{geometry}  % this can solve the margins
\begin{document}

\title{REFINE: RAG-based LLM Framework for Network Configuration}
%\title{On Error-free Network Configuration with RAG on LLMs} 

\author{Geovanny Palomino Roldan, Vishnu Komanduri~\IEEEmembership{Student Member,~IEEE}, Yao Sun, \\ Ziqian Dong \IEEEmembership{Senior Member,~IEEE}, and Roberto Rojas-Cessa~\IEEEmembership{Senior Member,~IEEE}
%, and Ziqian~Dong~\IEEEmembership{Senior Member,~IEEE}\\
%\author{Mikhail~Smirnov, Ziqian~Dong, and Roberto Rojas-Cessa 
\thanks{G. Palomino-Roldan and Yao Sun are with the Department of Social Sciences and Humanities, New Jersey Institute of Technology, Newark, NJ, 07102. Email: \{gp336, yao.sun\}@njit.edu. V. Komanduri and R. Rojas-Cessa are with the Network and Intelligent System Laboratory, Dept. of Electrical and Computer Eng., New Jersey Institute of Technology, Newark, NJ, 07102, Email: \{vk, rcessa\}@njit.edu. Z. Dong is with the Department of Electrical and Computer Engineering, New York Institute of Technology, New York, NY, 10023. Email: ziqian.dong@nyit.edu}
%; \protect \\ %Z. Dong is with the Department of Electrical and Computer Engineering, New York Institute of Technology, New York, NY, 10023.
%E-mail: ziqian.dong@nyit.edu.}
}

\maketitle
\begin{abstract}
Large Language Models (LLMs) trained primarily on general-purpose knowledge have demonstrated limited effectiveness in generating error-free responses for specialized application domains. Their broad training objectives prioritize general knowledge across diverse topics, leaving domain-specific tasks such as network configuration insufficiently represented. In this work, we address this challenge by proposing a framework that applies Retrieval-Augmented Generation (RAG) to a Meta-Llama-3.1-8B base model fine-tuned on a network configuration dataset. We test the proposed scheme across four core categories of network configuration tasks and verify the results using a network simulator. Our results show that the RAG-supported small LLM significantly improves the generation of network configuration commands from general network management prompts. We further demonstrate that generation accuracy varies across tasks and benefits from targeted prompt partitioning in complex scenarios. In particular, Internet Protocol addressing achieves accuracy rates above 95\%, while routing configuration reaches up to 92.8\% when the generated command sets are evaluated using a pass/fail criterion within an emulated network environment.
\end{abstract}

\section{Introduction}

Large Language Models (LLMs) have demonstrated remarkable capabilities in natural language processing across a wide range of domains, providing useful tools for accelerating language-related tasks, notably program code generation. However, widely deployed models such as OpenAI ChatGPT \cite{openai}, Anthropic Claude \cite{Anthropic2024}, and Microsoft Copilot \cite{microsoftcopilot}, are primarily trained for general-purpose applications and are therefore considered general-purpose LLMs. When applied to domain-specific applications, particularly engineering tasks such as network management and configuration, these models may fail to provide reliable and error-free responses.
Network configuration commands constitute highly specialized technical knowledge and are not necessarily well represented in the training data of general-purpose LLMs. Furthermore, this domain is highly fragmented because each network equipment manufacturer may implement its own operating system, command syntax, and operational methodology. Equipment from different models or vendors may also implement similar functions using different commands or require model-specific parameters. Consequently, domain-specific adaptation is necessary to enable LLMs to acquire capabilities comparable to those demonstrated in code generation.
The use of LLMs for network management and configuration has recently attracted increasing interest \cite{Bogdanov2024, komanduri2025optimizing,komanduri2025partitioning}. 

Existing approaches primarily explored the use of general-purpose LLMs through prompt engineering \cite{jeong2024s}. In these approaches, the internal operation of the LLM is effectively treated as a black box, and the user relies on carefully designed prompts to obtain correct configuration commands. Other approaches have incorporated network design information into the prompts, allowing LLMs to reduce the configuration workload while shifting a greater portion of the design responsibility to the user \cite{komanduri2025optimizing}. Additional approaches have explored the use of specialized prompt representations, including network schematics, by exploiting the multimodal capabilities of LLMs \cite{komanduri2025partitioning}. Fine-tuning an LLM is becoming of interest to improve LLM knowledge on domain-specific applications \cite{han2024finetuning}. However, training data are required to supervise the fine-tuning process. Although fine-tuning LLM for network applications has been explored and shown promising results, their accuracy remains insufficient for reliable use in practical network management scenarios.

An LLM capable of generating error-free network configuration commands can significantly improve network implementation and management by enabling network managers to generate configuration codes without spending substantial time developing and debugging scripts. This requirement, together with the current state of LLM-based network automation, raises the following question: What type and amount of training are required to achieve reliable and error-free network configuration commands?

In this work, we proposed REFINE; a framework that employs Retrieval-Augmented Generation (RAG) with a fine-tuned small LLM to improve the accuracy of network configuration commands generated by the model. Fine-tuning provides additional training on domain-specific data, enabling the model to adapt its parameters to specialized network configuration tasks. However, given the probabilistic nature of LLM generation and the requirement for error-free responses, additional mechanisms are necessary to improve reliability. Therefore, we propose the integration of RAG to provide the LLM with relevant configuration knowledge during inference and further improve the response accuracy.

We evaluate REFINE on four network-configuration categories: Internet Protocol addressing and port configuration (IP); active routing configurations supporting multiple routing protocols (routing); Virtual Local Area Network configurations (VLAN); and Access Control Lists (ACL), which support flow classification and network security. To fine-tune the LLM and evaluate the proposed RAG approach, we construct a dataset containing 3,000 verified training samples.% and 1,000 testing prompts, with the four configuration categories uniformly distributed.

The contributions of this paper are as follows: 1) the development of a fine-tuning and evaluation dataset containing a large number of verified network-configuration samples; and 2) the adaptation of Meta Llama-3.1-8B as a small LLM through fine-tuning and RAG to improve the accuracy of generated network-configuration commands. These combined contribution as presented as the REFINE framework.

The remainder of this paper is organized as follows: Section \ref{sec:related-work} presents related work on RAG and network configuration. Section \ref{sec:methodology} introduces REFINE framework. Section \ref{sec:results} presents the test case design and the results. Section \ref{sec:conclusions} presents our conclusions.

\section{Related Work}
\label{sec:related-work}

RAG extends Large Language Models (LLMs) by combining parametric knowledge with information retrieved from external sources. Guu et al. \cite{guu2020realm} introduced Retrieval-Augmented Language Model Pre-Training (REALM), demonstrating that LLMs can access external corpora through a trainable retrieval mechanism, improving modularity by separating knowledge storage from model parameters. Lewis et al. \cite{lewis2020rag} formalized RAG by combining a pretrained generator with a dense vector index and neural retriever, establishing the retriever-generator architecture underlying modern RAG systems. Karpukhin et al. \cite{karpukhin2020dpr} advanced semantic retrieval through Dense Passage Retrieval (DPR), while Izacard et al. \cite{izacard2021fid} proposed Fusion-in-Decoder (FiD) to effectively aggregate information from multiple retrieved passages. Subsequent work addressed the limitations of static retrieve-then-generate approaches. Asai et al. \cite{asai2024selfrag} proposed Self-RAG, which enables models to determine when retrieval is needed and critique retrieved evidence and generated responses, while corrective RAG approaches address poor retrieval results \cite{yan2024crag}. Gao et al. \cite{gao2024ragsurvey} identified retrieval, augmentation, and generation as interconnected components and highlighted challenges including hallucination, retrieval noise, chunking, context length, knowledge updating, and evaluation.

These developments are particularly relevant to network configuration, where accurate command generation requires knowledge of device syntax, protocols, software versions, vendor-specific commands, topologies, and operational policies. Wang et al. \cite{wang2024netconfeval} evaluated LLMs for network configuration and demonstrated their potential, while highlighting their unreliability, prompt sensitivity, and the need for appropriate technical information. Abane et al. \cite{abane2024assistant} combined LLMs, document retrieval, and knowledge graphs for network management, whereas Chakraborty et al. \cite{chakraborty2024configuration} investigated LLM-based configuration automation for service-provider networks. Lira et al. \cite{lira2025zerotouch} further explored zero-touch configuration through generation, verification, and deployment from natural-language intents. Adanza et al. \cite{adanza2025generative} integrated RAG with the TeraFlowSDN controller for intent-based network operations, showing improved factual accuracy with an appropriate knowledge base.
\begin{figure*}[htbp!]
    \centering
    \includegraphics[width=0.8\linewidth]{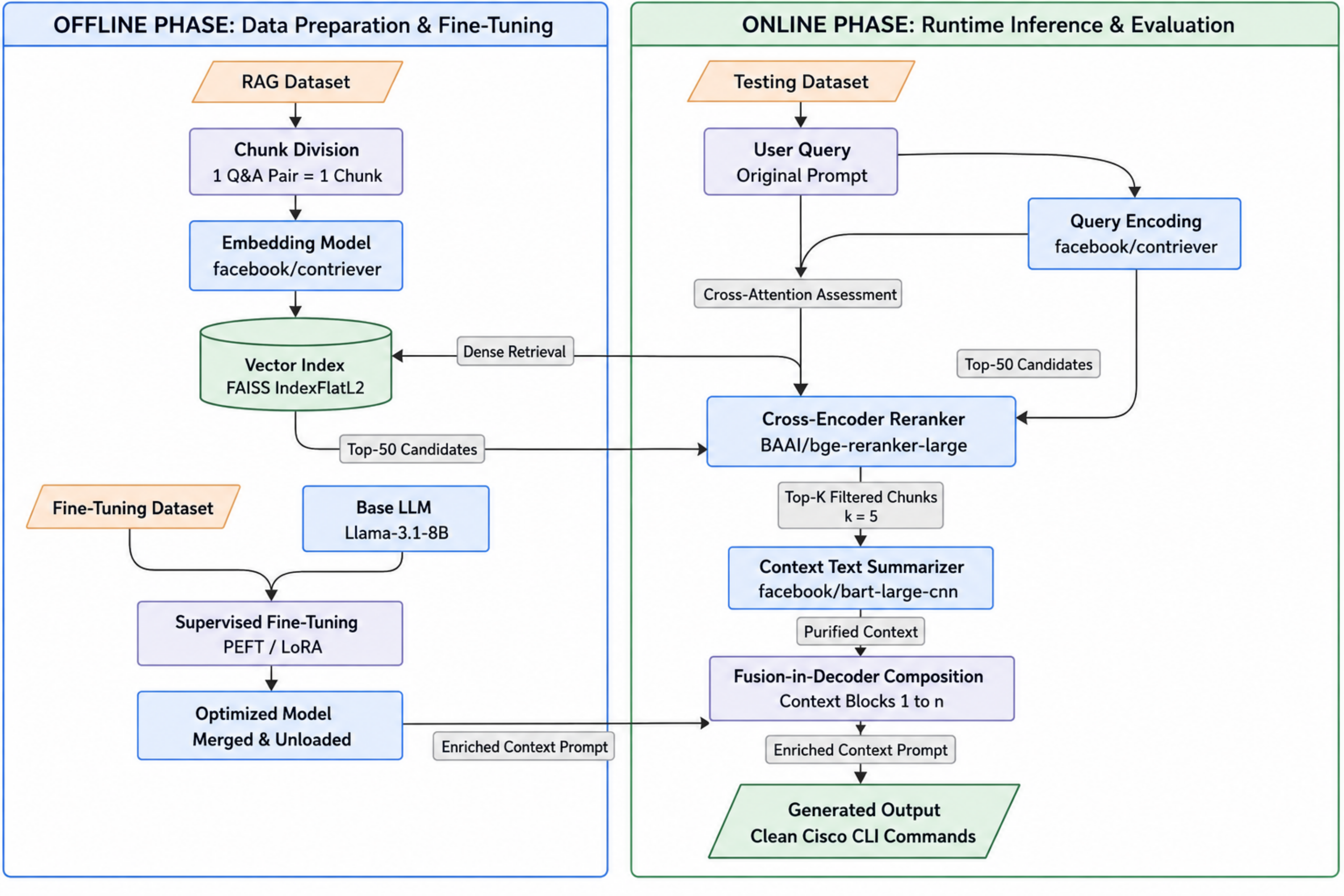}
    \caption{Structural architecture of REFINE; a hybrid RAG on a fine-tuned LLM for network configuration.}
    \label{fig:architecture}
\end{figure*}

This paper focuses on using training data covering diverse network configuration categories to apply RAG on a fine-tuned Meta Llama-3.1-8B LLM for network implementation and management as network equipment configuration. A portion of the training corpus is dedicated to retrieval augmentation, enabling the model to access relevant configuration knowledge during inference, with the objective of generating network-device configuration command lists with zero errors.
%%%%%%%%%%%%%%%%%%%%%%%%%%%%%%%%%%%%%%%%%%%%%%%%%%%%%%
\section{REFINE Methodology}
\label{sec:methodology}

The proposed network configuration framework, \textsc{REFINE}, implements a RAG architecture integrated with a customized LLM to automate the generation of accurate Cisco Command Line Interface (CLI) configuration commands. As illustrated in the structural architectural overview in Figure~\ref{fig:architecture}, the operational life cycle of the system is structurally divided into an asynchronous offline preparation phase and a dynamic online inference pipeline.

\subsection{Asynchronous Offline Preparation Phase}
During the offline preparation phase, knowledge representation and parametric domain adaptation are executed independently to establish distinct knowledge boundaries.

\subsubsection{Domain Knowledge Indexing}
The domain knowledge base is established through the ingestion of a structured networking training corpus. To maintain operational intent and prevent semantic fragmentation across multi-line configuration blocks, each question-and-answer (Q\&A) pair is mapped strictly to an individual text chunk. These chunks are converted into dense vector representations using the Contriever model \cite{izacard2021fid}, an un-supervised dual-encoder architecture optimized for information retrieval. The resulting embeddings are indexed within a Facebook AI Similarity Search (FAISS) vector database using an \texttt{IndexFlatL2} configuration, enabling high-throughput geometric similarity searches based on Euclidean distance.

\subsubsection{Parametric Fine-Tuning and Dataset Separation}
In parallel, domain-specific adaptation is achieved by fine-tuning the \texttt{Meta-Llama-3.1-8B} base architecture. To ensure strict methodological rigor and prevent evaluation data leakage, the training corpus used for parameter optimization is functionally decoupled from the runtime evaluation datasets. 

We employ Parameter-Efficient Fine-Tuning (PEFT) \cite{han2024finetuning} through Low-Rank Adaptation (LoRA)~\cite{hu2021lora} over a specialized dataset containing explicit networking constraints. Fine-tuning adjusts the attention weights to internalize Cisco CLI syntactic rules and parameter boundaries. Upon completion of the training process, the LoRA adapter weights are permanently merged into the base model parameters, yielding a single unified deployment model. The hyperparameter configuration for the fine-tuning process is detailed in Table \ref{tab:hyperparameters}.

\begin{table}[t]
\centering
\caption{Fine-Tuning Hyperparameter Configuration}
\label{tab:hyperparameters}
\begin{tabular}{ll}
\hline
\textbf{Hyperparameter} & \textbf{Value} \\
\hline
LoRA Rank ($r$) & 8 \\
LoRA Scaling Alpha ($\alpha$) & 16 \\
LoRA Dropout & 0.1 \\
LoRA Bias & None \\
Base Learning Rate ($\eta$) & $2 \times 10^{-4}$ \\
Weight Decay ($\lambda$) & 0.01 \\
Gradient Accumulation Steps & 32 \\
Micro Batch Size ($B$) & 2 \\
Epochs ($E$) & 3 \\
\hline
\end{tabular}
\end{table}

\begin{figure}[ht]
\centering
\begin{minipage}[b]{0.48\textwidth}
       %\vspace{0pt}
    \begin{tcolorbox}[
      colback=blue!3,
      colframe=blue!55!black,
      fonttitle=\bfseries,
      boxrule=0.8pt,
      arc=2mm,
      left=3mm,
      right=3mm,
      top=2mm,
      bottom=2mm,
    ]
    \small
    \setlength{\emergencystretch}{30em}
    Generate Cisco CLI commands to configure a router, the router's hostname should be set to BR\_RTR. Its GigabitEthernet 0/0/0 interface should be configured with an IP address of 172.16.1.1 and a subnet mask of 255.255.255.0
    \end{tcolorbox}
    \vspace{-5pt}
    \subcaption{IP prompt}    
\end{minipage}
\hfill
\vspace{1pt}
\begin{minipage}[b]{0.48\textwidth}
    \vspace{0pt}
    \begin{tcolorbox}[
      colback=blue!3,
      colframe=blue!55!black,
      fonttitle=\bfseries,
      boxrule=0.8pt,
      arc=2mm,
      left=3mm,
      right=3mm,
      top=2mm,
      bottom=2mm,
    ]
    \small
    \setlength{\emergencystretch}{30em}
    Generate Cisco CLI Commands for a network with two routers. The first router has a hostname of R-ISP and interface GigaBitEthernet0/0/0 of R-ISP has an IP address of 203.0.113.1 and subnetmask of 255.255.255.248. The second router has a hostname of R-Client and interface GigaBitEthernet0/0/0 of R-Client has an IP address of 203.0.113.2 and subnetmask of 255.255.255.248. Add an standard ACL Rule for interface GigaBitEthernet0/0/0 of R-ISP to deny all IP traffic with a destination in the 10.1.1.0/24 network. Add an extended ACL Rule for interface GigaBitEthernet0/0/0 of R-Client to permit only the host 192.168.200.50 for all traffic.
    \end{tcolorbox}
    \vspace{-5pt}
    \subcaption{ACL prompt}
\end{minipage}
\hfill
\vspace{2pt}
\begin{minipage}[b]{0.48\textwidth}
    \vspace{0pt}
    \begin{tcolorbox}[
      colback=blue!3,
      colframe=blue!55!black,
      fonttitle=\bfseries,
      boxrule=0.8pt,
      arc=2mm,
      left=3mm,
      right=3mm,
      top=2mm,
      bottom=2mm,
    ]
    \small
    \setlength{\emergencystretch}{30em}
    Provide Cisco CLI Commands for a network with three routers. Router R1 (hostname R1) has GigabitEthernet 0/0/0 with IP 10.1.1.1/24 connected to R2, GigabitEthernet 0/0/1 with IP 10.1.2.1/24 connected to R3, and GigabitEthernet 0/0/2 with IP 192.168.50.1/24 for a local LAN. Router R2 (hostname R2) has GigabitEthernet 0/0/0 with IP 10.1.1.2/24 connected to R1. Router R3 (hostname R3) has GigabitEthernet 0/0/0 with IP 10.1.2.2/24 connected to R1. Ensure OSPF (process ID 10) routing is configured for all networks.
    \end{tcolorbox}
    \vspace{-5pt}
    \subcaption{Route prompt}
\end{minipage}
\hfill
\vspace{3pt}
\begin{minipage}[b]{0.48\textwidth}
    \vspace{0pt}
    \begin{tcolorbox}[
      colback=blue!3,
      colframe=blue!55!black,
      fonttitle=\bfseries,
      boxrule=0.8pt,
      arc=2mm,
      left=3mm,
      right=3mm,
      top=2mm,
      bottom=2mm,
    ]
    \small
    \setlength{\emergencystretch}{30em}
    Provide Cisco CLI commands to set up three VLANs on a Cisco switch. VLAN 50 is named Management and uses IP address 10.0.50.1 with subnet mask 255.255.255.0. VLAN 60 is named Guests and uses IP address 10.0.60.1 with subnet mask 255.255.255.0. VLAN 70 is named Printers and uses IP address 10.0.70.1 with subnet mask 255.255.255.0. Configure FastEthernet 0/1 through FastEthernet 0/3 as access ports for the Management VLAN, FastEthernet 0/4 through FastEthernet 0/6 for the Guests VLAN, and FastEthernet 0/7 through FastEthernet 0/8 for the Printers VLAN.
    \end{tcolorbox}
    \vspace{-5pt}
    \subcaption{VLAN prompt}
\end{minipage}

\caption{Example prompts}
\label{fig:prompts}
\end{figure}

\subsection{Dynamic Online Inference Pipeline}
The runtime inference pipeline processes user inputs through a multi-stage retrieval, re-ranking, and context compression chain prior to sequence generation.

\subsubsection{Multi-Stage Retrieval and Cross-Encoder Re-ranking}
When an evaluation query is submitted, it is converted into a query vector using the same Contriever embedding model. A coarse-grained similarity search is performed against the FAISS index to retrieve the top-50 candidate passages ($k_{\text{coarse}} = 50$).

To overcome the semantic capture limitations inherent to bi-encoder vector lookups, candidate passages are filtered through a fine-grained re-ranking stage. The input query and the 50 retrieved passages are passed as query-document pairs into the \texttt{BAAI/bge-reranker-large} cross-encoder model. By executing full cross-attention across the query-passage pairs, the cross-encoder computes precise relevance scores, selecting the top-5 most relevant context fragments ($k_{\text{fine}} = 5$).

\subsubsection{Context Compression and Fusion Prompting}
To prevent context window clutter and filter out redundant natural language descriptions, the filtered fragments pass through a context compression layer. We utilize a sequence-to-sequence summarization model driven by the \texttt{facebook/bart-large-cnn} architecture \cite{lewis2020rag} to condense technical passages into core syntax constraints. Defensive exception handling truncates anomalous text blocks if processing limits are reached, ensuring execution continuity.

The condensed context summaries are structured into a standardized Fusion-in-Decoder (FiD) prompt template. This template segregates system instructions, retrieved technical context, and the user query. The unified prompt is injected into the fine-tuned \texttt{Llama-3.1-8B} model, which leverages its internalized syntactic memory alongside runtime context to generate the target Cisco CLI output. Post-processing cleans extraneous formatting tokens, outputting execution-ready command scripts.

%%%%%%%%%%%%%%%%%%%%%%%%%%%%%%%%%%%%%%%%%%%%%%%%%%%%%%%

%%%%%%%%%%%%%%%%%%%%%%%%%%%%%%%%%%%%%%%%%%%%%%%%%%%%%%%
%%%%%%%%%%%%%%%%%%
\section{Experimental Results and Discussion}
\label{sec:results}

To systematically evaluate the \textsc{REFINE} framework, we analyze model performance across four core computer networking domains: Internet Protocol addressing (IP), Access Control Lists (ACL), Routing protocols (Routing), and Virtual Local Area Networks (VLAN). Functional compliance is verified using automated execution within the Graphical Network Simulator-3 (GNS3) environment under a strict binary Pass/Fail criteria.

To address evaluation fairness and isolate the individual contributions of each architectural component, the experimental design is structured into two main analytical parts: a standardized four-case ablation study on a symmetric evaluation dataset ($N=250$ prompts per domain), and an independent evaluation of prompt partitioning under asymmetric testing conditions. Figure \ref{fig:prompts} showcases examples of some of the prompts used for evaluation.

A structural overview summarizing the technical matrix of all five experimental configurations is provided in Table \ref{tab:experimental_matrix}. As highlighted in the matrix, Cases 1 through 4 constitute a standardized ablation study evaluated on a symmetric testing profile ($N=250$ prompts per category), whereas Case 5 represents an independent evaluation designed to stress-test prompt partitioning under asymmetric conditions.

\subsection{Standardized Component Ablation Study (Cases 1–4)}
\label{sec:ablation_study}

Cases 1 through 4 evaluate the incremental integration of parametric fine-tuning, explicit rule enforcement, context decoupling, and domain-partitioned tagging. All four cases are evaluated against an identical, balanced testing corpus consisting of 250 verified prompts per category to ensure direct comparability.

\subsubsection{Case 1: Baseline Architecture}
The experimental baseline evaluates the untuned \texttt{Meta-Llama-3.1-8B} base model operating exclusively with standard RAG. The external retrieval database contains 3,000 standard network prompts evenly distributed across IP, ACL, Routing, and VLAN domains. As shown in Figure \ref{fig:ablation_results}, the baseline model achieves modest functional approval rates (37.6\% IP, 37.2\% ACL, 58.0\% Routing, 49.2\% VLAN), illustrating the limitations of general-purpose LLMs when generating syntax-exact CLI configurations without domain adaptation.

\subsubsection{Case 2: Homogeneous Rule-Augmented Framework}
Case 2 introduces supervised fine-tuning over a dataset enriched with explicit syntactic rules enclosed in \texttt{<INFO>} tags, while concurrently deploying the identical rule-augmented corpus as the runtime RAG knowledge base. Jointly reinforcing rule boundaries across both parametric memory and external context yields significant accuracy improvements across all categories, reaching 93.6\% in IP and 87.2\% in Routing and VLAN.

\subsubsection{Case 3: Heterogeneous Hybrid Configuration}
Case 3 investigates the decoupled effect of parametric adaptation versus non-parametric context. The model retains the rule-augmented fine-tuning weights from Case 2 but executes runtime RAG over the baseline database lacking \texttt{<INFO>} tags. While IP accuracy peaks at 95.2\% and Routing at 92.8\%, ACL accuracy yields 83.2\%. This isolation confirms that while fine-tuning internalizes fundamental CLI syntax, complex multi-parameter matching (such as extended ACL logic) benefits from explicit external context cues during inference to achieve peak accuracy.

\subsubsection{Case 4: Domain-Partitioned Tagging}
Case 4 evaluates target semantic tagging (\texttt{[ACL\_TYPE=EXTENDED]}) during fine-tuning, combined with a domain-divided RAG architecture over a 1,875-prompt database. Restricting context retrieval strictly to the input query's target domain eliminates cross-domain retrieval noise. Under the symmetric 250-prompt test set, this configuration achieves functional compliance rates of 73.2\% in IP, 68.4\% in ACL, 79.2\% in Routing, and 90.4\% in VLAN, demonstrating strong domain isolation performance particularly in complex network layers.

\begin{table*}[t]
\centering
\caption{Structural Matrix of Experimental Scenarios}
\label{tab:experimental_matrix}
\begin{tabular}{lllll}
\hline
\textbf{Case} & \textbf{LLM State} & \textbf{Fine-Tuning Data (Prompts)} & \textbf{RAG Database Input (Prompts)} & \textbf{Testing dataset (Prompts)} \\
\hline
\multicolumn{5}{c}{\textbf{\textit{Part A: Standardized Component Ablation Study}}} \\
\hline
Case 1 & Base Model & None (Untuned) & 3,000 Standard Prompts & 1000 Prompts, Symmetric (250/cat) \\
Case 2 & Fine-Tuned & 3,000 with \texttt{<INFO>} Rules & 3,000 with \texttt{<INFO>} Rules & 1000 Prompts, Symmetric (250/cat) \\
Case 3 & Fine-Tuned & 3,000 with \texttt{<INFO>} Rules & 3,000 Standard Prompts & 1000 Prompts, Symmetric (250/cat) \\
Case 4 & Fine-Tuned & 3,000 with Tagging & 1,875 Prompt-Divided Data & 1000 Prompts, Symmetric (250/cat) \\
\hline
\multicolumn{5}{c}{\textbf{\textit{Part B: Independent Prompt Partitioning Stress Test}}} \\
\hline
Case 5 & Fine-Tuned & 3,000 with Tagging & 1,875 Prompt-Divided Data & \makecell[l]{250 for IP, 670 for ACL,\\260 for Routing and 482 for VLAN\\1662 Total, Asymmetric (Partition)} \\
\hline \\
\hline
\end{tabular}
\end{table*}

% -------------------------------------------------------------
% FIGURE 2: Ablation Results (Cases 1-4)
% -------------------------------------------------------------

\begin{figure}[t]
    \centering
    \includegraphics[width=1\linewidth]{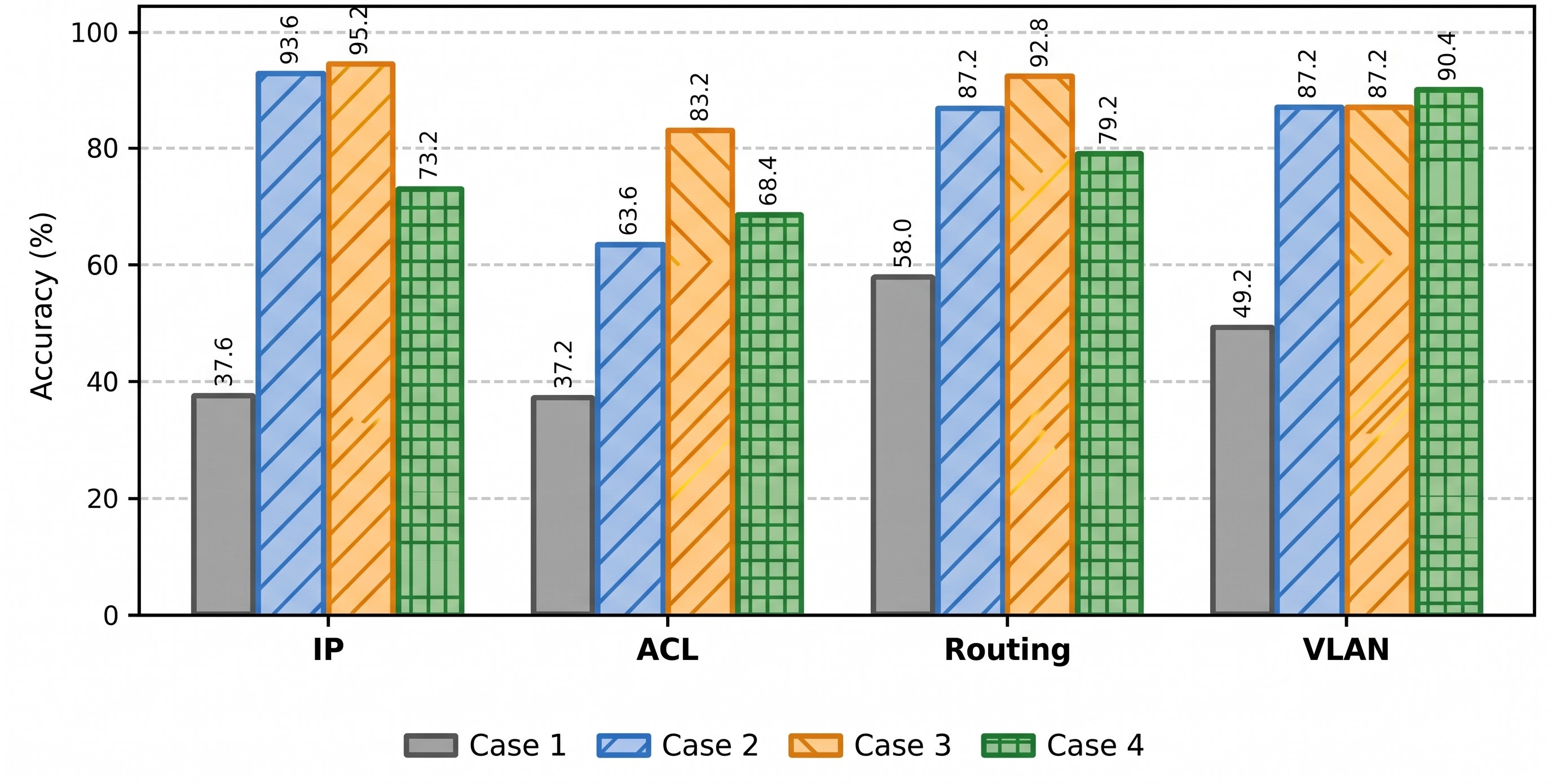}
    \caption{Functional accuracy across networking domains for the standardized component ablation study (Cases 1–4) evaluated on the symmetric test dataset ($N=250$ prompts per category).}
    \label{fig:ablation_results}
\end{figure}

\subsection{Stress Testing and Prompt Partitioning Analysis (Case 5)}
\label{sec:case5_partition}

To evaluate model resilience under long, operationally dense configuration requests, Case 5 maintains the fine-tuning tagging and domain-divided RAG framework of Case 4, but introduces an asymmetric testing profile. Rather than adding out-of-domain concepts, complex baseline prompts were systematically fragmented into smaller, isolated testing units. This prompt-partitioning process primarily targets the ACL domain due to its high density of operational constraints.

\begin{figure}[t]
    \centering
    \includegraphics[width=1\linewidth]{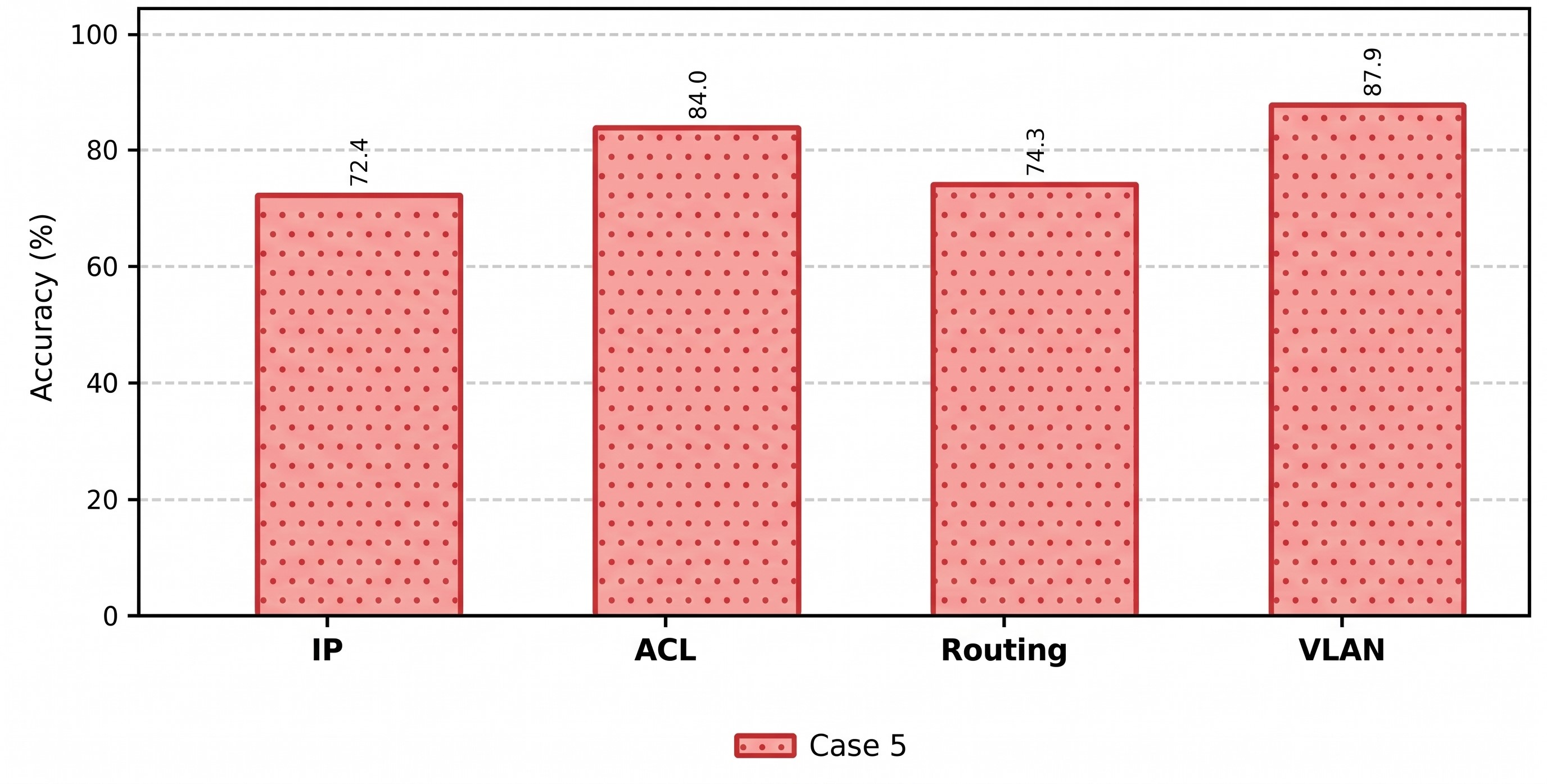}
    \caption{Functional approval rates under the asymmetric prompt-partitioned testing profile (Case 5: 250 IP, 670 ACL, 260 Routing, and 482 VLAN prompts).}
    \label{fig:partition_results}
\end{figure}

The evaluation corpus for Case 5 comprises 250 prompts for IP, 670 for ACL, 260 for Routing, and 482 for VLAN. Because both the testing distribution and prompt granularity are modified, Case 5 is analyzed independently from the symmetric ablation matrix. As illustrated in Figure~\ref{fig:partition_results}, functional approval rates remain robust under partitioned conditions: IP achieves 72.4\%, ACL reaches 84.0\%, Routing yields 74.3\%, and VLAN obtains 87.9\%. These results indicate that fragmenting dense configuration prompts mitigates context window saturation without degrading rule adherence in complex security classifications.

% -------------------------------------------------------------
% FIGURE 3: Case 5 Partition Results (NEW FIGURE)
% -------------------------------------------------------------

\subsection{Functional Validation via GNS3 Emulation}
\label{sec:gns3_validation}

All Cisco CLI command sequences generated across the five experimental scenarios were dynamically validated within the Graphical Network Simulator-3 (GNS3) emulation platform running Cisco IOS. Evaluation follows a deterministic binary classification paradigm:

% \begin{itemize}
%     \item \textbf{Pass:} The CLI sequence is syntactically correct, compiles without errors or warnings in the Cisco IOS emulator, and successfully transitions the virtual device to the target operational state. 
%     \item \textbf{Fail:} The sequence triggers CLI syntax errors, misconfigures interface parameters, or violates architectural constraints (e.g., numerical boundaries for standard vs. extended ACLs).
% \end{itemize}

\noindent\hangindent=0.4em\hangafter=1
\textbullet\ \makebox[3.2em][l]{\textbf{Pass:}}The CLI sequence is syntactically correct, compiles without errors or warnings in the Cisco IOS emulator, and successfully transitions the virtual device to the target operational state.\par
\smallskip
\noindent\hangindent=0.4em\hangafter=1
\textbullet\ \makebox[3.2em][l]{\textbf{Fail:}}The sequence triggers CLI syntax errors, misconfigures interface parameters, or violates architectural constraints (e.g., numerical boundaries for standard vs. extended ACLs).

All accuracy metrics reported in Figures \ref{fig:ablation_results} and \ref{fig:partition_results} reflect empirical functional compliance within this emulated network environment.

\subsection{Exploratory Trend Analysis of Dataset Parameters}
\label{sec:correlation_analysis}

To investigate structural relationships within the data pipeline, Pearson correlation coefficients ($r$) and corresponding $p$-values were computed across the database parameters: Total Prompts (reflecting joint pipeline density) and Unique Prompts (reflecting structural diversity) against functional approval rates. Table \ref{tab:correlation_results} summarizes these metrics.

Given the constrained sample size ($N=5$ experimental scenarios), this analysis is interpreted strictly as an exploratory observation of data trends rather than a conclusive proof of causality.

\begin{table}[H]
\caption{Pearson Correlation Coefficients ($r$) and Significance ($p$-values) Between Database Parameters and Functional Approval Rates}
\label{tab:correlation_results}
\centering
{\footnotesize
\begin{tabular}{|ccccc|}
\hline
Network & Total      &     $p$-value   & Unique     & $p$-value \\
Domain & Prompts ($r$)& (Total) & Prompts ($r$) &  (Unique)\\ \hline
IP     & 0.987       & 0.0017~(**) & -0.063   & 0.9200~(ns)                 \\
ACL    & 0.885       & 0.0459~(*)  & 0.427    & 0.4730~(ns)                 \\
Router & 0.974       & 0.0049~(**) & -0.105   & 0.8663~(ns)                 \\
VLAN   & 0.978       & 0.0039~(**) & 0.381    & 0.5268~(ns)                 \\ \hline
\end{tabular}
\begin{flushleft}
\tiny \textbf{Significance Legend:} (**) Highly significant at $p < 0.01$; (*) Statistically significant at $p < 0.05$; (ns) Non-significant at $p \ge 0.05$.
\end{flushleft}
}
\end{table}

\subsubsection{Observational Trends in Deterministic Domains}
In deterministic domains such as IP addressing and Routing, functional accuracy exhibits a strong positive correlation with Total Prompt volume ($r = 0.987$ and $r = 0.974$, respectively; $p < 0.01$). This trend suggests that reinforcing identical syntax structures across both parametric memory and RAG context aligns with higher generation stability in predictable protocol configurations. Conversely, correlations with Unique Prompts in these domains were non-significant ($r = -0.063$ for IP; $r = -0.105$ for Routing), indicating that expanding dataset diversity without localized parameter reinforcement provides limited operational benefit for fixed-syntax commands.

\subsubsection{Observational Trends in Complex Domains}
For multi-layered domains such as ACL and VLAN, strong correlations with Total Prompts persist ($r = 0.885$ for ACL; $r = 0.978$ for VLAN). Additionally, both domains display positive directionality regarding Unique Prompt volume ($r = 0.427$ for ACL; $r = 0.381$ for VLAN). Although these unique prompt correlations do not cross the strict statistical significance threshold due to the small sample size, the observational trend aligns with the structural mechanics of prompt partitioning in Case 5: breaking down long, complex CLI statements into discrete contextual units helps prevent context saturation while maintaining operational intent.
%%%%%%%%%%%%%%%%%%
%%%%%%%%%%%%%%%%%%%%%%%%%%%%%%%%%%%%%%%%%%%%%%%%%%%%%%%
%\section{Experimental Scenarios}
%\label{sec:experimental_scenarios}

\section{Conclusions}
\label{sec:conclusions}

In this paper, we presented \textsc{REFINE}, a hybrid framework that integrates RAG with a domain-adapted \texttt{Meta-Llama-3.1-8B} model to automate Cisco CLI configuration generation. By systematically evaluating our architecture through a component-wise ablation study, we demonstrated how combining multi-stage retrieval, cross-encoder re-ranking, context compression, and LoRA fine-tuning effectively mitigates CLI syntax hallucinations and preserves operational intent across diverse networking tasks.

Through standardized functional validation within the GNS3 emulation environment, our ablation analysis confirms that joint rule enforcement across parametric memory and non-parametric context yields substantial accuracy gains over baseline general-purpose models. Furthermore, independent evaluation of prompt partitioning (Case 5) highlights the operational value of fragmenting dense, multi-constraint queries. This strategy prevents context window saturation and expands unique contextual prompt states without introducing out-of-domain retrieval noise, a critical requirement for handling lengthy security classifications such as extended ACLs.

Exploratory trend analysis of pipeline data parameters reveals key structural insights for network automation architectures: highly deterministic layers (such as IP addressing and Routing) achieve optimal execution stability through structural repetition and multi-stage data alignment across RAG and fine-tuning datasets. Conversely, structurally dense layers (such as ACL and VLAN) benefit significantly from higher prompt granularity to overcome multi-parameter matching constraints. Overall, this work provides a transparent, empirical baseline for deploying small, domain-adapted language models in emulated network infrastructure management.
\bibliographystyle{IEEEtran}
\bibliography{references-rag}

\end{document}